\documentclass[11pt,a4paper]{article}
\usepackage[utf8]{inputenc}
\usepackage[T1]{fontenc}
\usepackage{lmodern}
\usepackage[british]{babel}
\usepackage[margin=2.5cm]{geometry}
\usepackage{microtype}
\usepackage{amsmath,amssymb,amsthm}
\usepackage{booktabs,array,graphicx}
\usepackage{xcolor}
\usepackage[round,authoryear]{natbib}
\usepackage{xurl}
\usepackage{hyperref}
\usepackage{setspace}
\usepackage{float}
\newtheorem{proposition}{Result}

\title{Jevons reconsidered: does the coal question apply to digital services in road transport?}
\author{Dietmar Janetzko \quad\quad Horacio Gonz\'alez-V\'elez\\[6pt]
\normalsize Cloud Competency Centre, National College of Ireland, Dublin, Ireland}
\date{}

\begin{document}
\maketitle

\begin{abstract}
In 1865 Jevons argued that a more economical use of coal would raise its consumption.
The same worry can be raised against digital technology in transport. We examine six
doubts that a finding about Victorian coal fits a navigation app or an automated lorry,
using a simple accounting identity for one digital measure in road transport and
illustrative values. We keep apart three ideas that are often merged: rebound, backfire,
and Jevons's claim about a whole economy.
Jevons's own mechanism, growth across an economy, does not carry over. Backfire can
still arise at the level of one service. Digital services often save little fuel but
cut the time and burden of travel. If travel responds to that burden even a third as
strongly as to travel time, this channel outweighs the fuel channel for services that
mainly save time, while the fuel channel alone would need responses far above those
measured. Computing adds a loss of its own. Energy backfire and emissions backfire part
company where the extra energy comes from a clean grid, and only a binding cap on the
whole system stops the second. Jevons is not a law of digitalisation, but his warning
holds where a service saves mainly time, where much of its promise is never realised,
where its computing runs on fuel, and where nothing holds travel back.
\end{abstract}

\section{Introduction}\label{sec:intro}

In 1865 William Stanley Jevons, then a young lecturer in Manchester, warned Britain
that its coal would not last. His book \emph{The Coal Question} contains a sentence
that energy economists still quote: ``It is wholly a confusion of ideas to suppose that
the economical use of fuel is equivalent to a diminished consumption. The very contrary
is the truth'' \citep{jevons1865}. Better engines, he argued, had made steam power
cheaper, cheaper power had found new uses, and Britain was burning more coal, not
less.

A century and a half later the same worry is raised against digital technology.
In studies of digital rebound the self-driving car is taken as the lead example
\citep{coroama2019}, and life-cycle work suggests that extra travel can cancel the carbon
gains of automated electric vehicles \citep{onat2023}. European transport policy, for its
part, counts digitalisation among the main means of cutting transport emissions
\citep{ec2020mobility}. If Jevons was right, part of that promise will be eaten by the
extra travel it invites, and in some cases all of it.

Can anything be learned from Jevons's reasoning today? Almost every circumstance has changed since Victorian Britain: the
scale at which efficiency acts, how saturated demand is, what the technology saves,
whether the technology itself uses energy, what the energy is made of, and the rules
that govern its use. Much of the literature has been concerned with whether the paradox holds
at all \citep{sorrell2009}.

Three ideas that are often merged in the debate are kept apart here. \emph{Rebound} is the part of an
engineered saving taken back by a change in behaviour. \emph{Backfire} is rebound larger
than the saving. \emph{Jevons's proposition} is a historical claim about a whole
economy: that cheaper use of a general-purpose fuel raised its total consumption through
growth. Six differences between Jevons's case and today's are examined.
We use a simple accounting identity for one digital measure in road transport and study
a few relationships within it, mostly between two quantities at a time, with
illustrative values. The identity leaves out the economy-wide effects on which Jevons
relied, so it cannot confirm his proposition. What it can show is whether backfire may arise at the
level of a single service, and by which route.

We find that Jevons's warning carries over, but in a modified form. His historical mechanism does not
transfer, but backfire can arise at the level of one service through a route he did not
describe. Digital services often save little fuel but cut the time and burden of travel.
If travel responds to that burden as it responds to travel time, this channel outweighs
the fuel channel on which the rebound literature has concentrated; this is the paper's
main argument. Computing adds a loss Jevons did not have, and the other doubts hold under
conditions we state. These conditions can be measured for real fleets.

Section~\ref{sec:jevons} recalls what Jevons argued and how his argument was later
read. The six doubts are stated in Section~\ref{sec:doubts}. Section~\ref{sec:model} sets out the
accounting framework, and Section~\ref{sec:tests} examines each doubt within it.
Section~\ref{sec:verdict} weighs what survives, and Section~\ref{sec:conclusion}
concludes.

\section{What Jevons argued}\label{sec:jevons}

\emph{The Coal Question} is a book about national power. Its subtitle names its
worry: \emph{the probable exhaustion of our coal-mines}. Jevons saw British industry,
trade and naval strength resting on cheap coal, and he expected the cheap seams to run
out within about a century while demand kept growing \citep{jevons1865}. His chapter
on the economy of fuel answered those who hoped that better engines would stretch the
supply. They would not, he argued, because every gain in the economy of fuel made coal
more useful and so raised the demand for it. His main example was taken from the Scottish
iron industry. The hot blast had cut the coal needed for a ton of iron to less than a
third of its former amount, and in Scotland this had been followed by a tenfold rise in
total consumption \citep[ch.~VII, second edition]{jevons1866}.

Three features of the argument matter here. Firstly, it concerns coal as an input to
production across a whole economy, not a single service bought by households. The
rise in coal use came from new engines, new industries and a growing economy, not from
the owners of one engine running it for longer. Secondly, Jevons wrote about the
quantity of a fuel and the wealth of a nation; carbon dioxide plays no part in it.
Thirdly, he did not argue that the economy of fuel was bad; he argued that it could not
be relied on to save coal.

The argument was largely set aside for a century and returned in the energy debates
after the oil crises. \citet{khazzoom1980} showed that more efficient household
appliances would save less energy than engineering estimates suggested, because the
lower cost of their service raised its use. \citet{brookes1990} went further and argued
that economically justified efficiency gains raise energy use across the economy.
\citet{saunders1992} named the claim the Khazzoom and Brookes postulate and showed that
neoclassical growth theory allows it under fairly ordinary assumptions. Energy
economics now distinguishes the direct rebound for a single service, indirect rebound
through other spending, and economy-wide effects \citep{greening2000,sorrell2007};
\emph{backfire} is the case in which the rebound exceeds the saving.

Historians of economic thought have warned against reading Jevons only through this
later lens. \citet{alcott2005} traces how the paradox was received and argues that it
concerns the scale of the whole economy, where efficiency drives growth.
\citet{missemer2012} shows that \emph{The Coal Question} contains more than the
rebound effect, including an early argument about the limits of substituting capital
for a natural resource. \citet{sorrell2009} reviews the evidence for backfire and finds
it suggestive but far from conclusive: economy-wide rebound is probably larger than
usually assumed, yet the paradox itself has not been shown. The direct rebound for car
travel, by contrast, has been measured many times. It mostly lies between ten and thirty per cent
\citep{small2007}, recent estimates tend to be lower, and short-run values lie below
long-run ones \citep{gillingham2016}. That is a long way from backfire, but it is a
response to the fuel cost of driving (not to the time a trip takes). The response to travel time, which we use later,
is a different quantity, and its long-run value can reach one \citep{goodwin1996}.

So the paradox now raised against digital technology is not quite the one Jevons
stated. His was about a whole economy and a single fuel; today's version is about one
service and its emissions. Whether the second follows from the first is the question of
this paper.

\section{Six reasons to challenge the analogy}\label{sec:doubts}

Each doubt is stated in its strongest form, and Section~\ref{sec:tests} returns to each one.

\paragraph{D1: Scale.} Jevons's paradox is an economy-wide effect. Coal was an input to
almost all production, and cheaper power changed what the economy could make. A route
planner or an automated driving system improves one service in one sector. Whatever
extra travel it causes, it cannot set off the kind of growth that the steam engine did.
If backfire depends on economy-wide effects, as \citet{alcott2005} and
\citet{sorrell2009} suggest, a single digital service should not produce it.

\paragraph{D2: Saturation.} Victorian demand for mechanical power was far from
satisfied; every fall in its cost opened new uses. Car travel per head in several rich
countries grew until about the turn of the millennium and has since stalled or fallen,
the pattern known as \emph{peak car} \citep{goodwin2013,kuhnimhof2013}. Where demand is
close to saturation, a cheaper trip should add little travel.

\paragraph{D3: What is saved.} The steam engine saved fuel, and Jevons's mechanism
runs through the price of the energy service. Many digital services save little fuel
compared with what they save in time: a better route, a shorter search for parking, a
journey on which the driver can work (in an automated vehicle). The rebound literature is built on fuel prices,
and fuel is a small share of the full cost of a car trip. If a measure barely changes
what a kilometre costs in money, the classical rebound should be small.

\paragraph{D4: Digital services use energy.} Steam technology had its own capital and
operating needs, but Jevons's rebound argument contains no energy overhead of the
improvement itself. A digital service needs sensors, communication and computing, on
board and in data centres \citep{masanet2020}, and their energy is consumed while the
service runs. His argument says nothing about this.

\paragraph{D5: Energy is not carbon.} Jevons had one fuel. Today the carbon content of
energy can fall on its own, as electricity grids decarbonise and vehicles are
electrified. More energy use need not mean more emissions, which is what climate
policy cares about.

\paragraph{D6: Rules.} Jevons's market had no limit on how much coal could be burnt.
European road transport today is regulated, if only in part: carbon dioxide standards
for new vehicles \citep{co2cars2023} and, from 2028, a carbon price on road fuels under
the second Emissions Trading System of the European Union (ETS2) \citep{ets2023}. A
binding cap on total emissions would make rebound in emissions impossible by
definition.

Taken together, these doubts make a serious case that Jevons's paradox is the wrong
frame for digital services in road transport. D1 and D2 say the effect should be small; D3 says it should
be weaker than the classical rebound; D4 says Jevons is silent on part of the problem;
D5 and D6 say that energy rebound need not become emissions rebound.

\section{A simple accounting framework}\label{sec:model}

The framework is small enough to be checked by hand. It follows one digital measure in road
transport and three quantities: the vehicle-kilometres driven, the energy they use and
the carbon dioxide they emit.

\paragraph{The promise and how much of it arrives.} A measure offers a gain $h$: the
share by which it would cut energy per vehicle-kilometre if everyone used it and
followed its advice. Only part of this arrives, and the share that does is called the
\emph{realised share} $k$, so the cut that actually happens is
\begin{equation}
a = k\,h .
\label{eq:a}
\end{equation}
The realised share bundles several steps: adopting the service, using it, following its
advice, achieving the saving on the road and keeping this up. One number is enough here;
a study built to predict would need each step on its own.

\paragraph{Two reasons to travel more.} Travel responds to its full cost, the money
and the time a trip takes (its generalised cost). A digital measure can lower both. The realised cut $a$
does not change the price of fuel, but each kilometre needs less of it and so costs less;
we call the extra travel this causes the \emph{fuel channel}. Many services also cut the
time and effort of travel by a share $\tau$: a faster route, a shorter search for
parking, an easier booking. The extra travel this causes is the \emph{time channel}. An elasticity says by how many per cent travel rises when a cost falls by one
per cent. With $\beta_f$ the elasticity of travel with respect to fuel cost and
$\beta_t$ the elasticity with respect to time cost, the extra travel as a share of the
original is
\begin{equation}
\nu = m\,(\beta_f\,a + \beta_t\,\tau) .
\label{eq:nu}
\end{equation}
Here $\tau$ is an \emph{effective} cut in the time and burden part of generalised
cost, not a saving in clock time. A shorter journey, an easier booking and time on board
that can be used for work need not move travel by the same amount. A study of a real
service has to translate its savings into $\tau$; here $\tau$ is taken as given.

The factor $m$ scales this response. At $m = 1$ travel grows as the elasticities imply;
road pricing or access limits mean $m < 1$; freed road space that attracts new traffic
means $m > 1$. Its value is varied to see what happens; it is not a measured effect of any
policy. Saturated demand shows up in lower elasticities, not in $m$, although in
Eq.~\eqref{eq:nu} both lower the extra travel in the same way.

\paragraph{Energy.} Computing adds energy of its own. We write it as $d$, the computing
energy per vehicle-kilometre relative to the baseline propulsion energy per
vehicle-kilometre, so that it grows with travel, as onboard computing and per-trip cloud
requests do. Fixed loads that do not grow with travel, such as idle servers or model
training, would need a separate term; they are excluded here. Energy after the measure,
relative to before, is then
\begin{equation}
\frac{E_1}{E_0} = (1+\nu)\,(1-a+d) .
\label{eq:E}
\end{equation}
The first factor is the extra travel, the second the energy per kilometre. When their
product is above one we speak of \emph{energy backfire}. \emph{Emissions backfire}, a
rise in carbon dioxide, can differ from it once the carbon content of energy enters
(D5). The results below follow from Eqs.~\eqref{eq:nu} to \eqref{eq:E} by simple
rearrangement, and they are stated without proofs.

\paragraph{Two classes of service.} A \emph{network-wide} measure, such as traffic
signal control, changes conditions for all traffic, so $\tau$ and $d$ do not depend on
$k$. A \emph{user-mediated} service, such as a routing app, acts only through its users:
its time cut and its computing scale with $k$, just as its energy saving does. Where we
give one number, it is for the network-wide reading, which gives the larger time
response.

\paragraph{What the framework leaves out.} It holds the direct rebound and travel induced
by saved time. It leaves out indirect rebound through other spending, economy-wide
effects, switches between modes and new destinations. Leaving out indirect and
economy-wide rebound favours the sceptic. Leaving out mode switches does not: a service
that makes driving easier can draw trips from public transport, cycling or walking, which
would add to the extra driving. On balance the framework is more likely to understate
backfire than to overstate it.

\paragraph{What kind of claim this is.} The framework is a form of bookkeeping
for checking claims before a service is introduced. It is not a forecast, and it has not been
fitted to data. It shows what must be true for a
promised gain to become an absolute cut, and its conclusions depend on the values put
in. Whether the behavioural values describe what happens when a service is deployed is
a question this paper does not settle.

\begin{figure}[t]
\centering
\includegraphics[width=\textwidth]{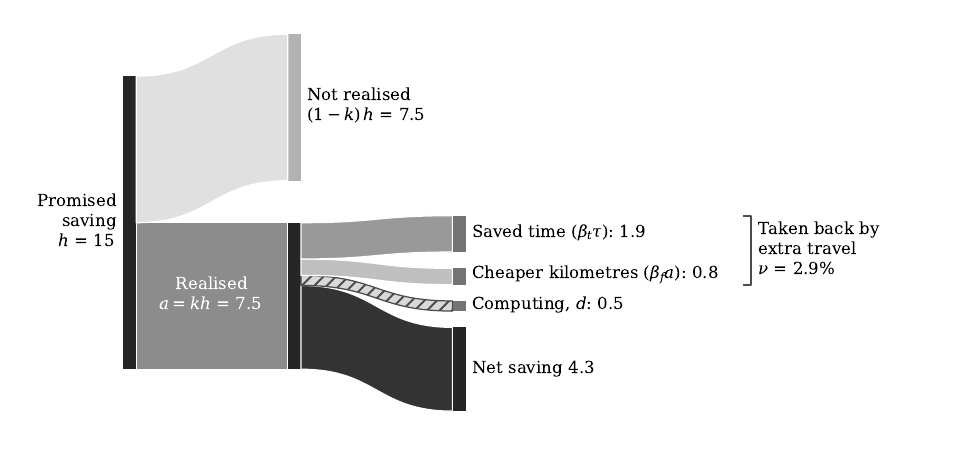}
\caption{Where the promised saving of the reference service goes, in per cent of the
original energy use: $h = 15\%$, $k = 0.5$, $\tau = 5\%$, $d = 0.5\%$, $m = 1$. The
width of each band is proportional to its share. Illustrative values.}
\label{fig:sankey}
\end{figure}

\paragraph{The reference service.} Most results are shown for one stylised case, which
we call the \emph{reference service}: a measure that saves a fair amount of energy and a
little time, such as an eco-routing or fleet management system. It promises a saving
$h = 15\%$, of which a share $k = 0.5$ is realised; it cuts the time cost of travel by
$\tau = 5\%$ and needs computing equal to $d = 0.5\%$ of the original energy. The
elasticities are $\beta_f = 0.12$ and $\beta_t = 0.40$, and $m = 1$. These values are
chosen to illustrate the results, not measured for a real service. Appendix~\ref{app:notation}
lists all symbols. The two elasticities are of the order
measured for car travel in the United States, $\beta_f$ with respect to fuel cost and
$\beta_t$ with respect to the time cost of travel \citep{taiebat2019}; the long-run response
to travel time may reach 1.0 \citep{goodwin1996}. With these values the measure cuts
energy use by 4.3\%. Figure~\ref{fig:sankey} shows where the promised saving goes. Half
of it is never realised. Of the 7.5\% that is, extra travel of 2.9\% takes back
2.7 points, two thirds of them through saved time and one third through cheaper kilometres,
and computing takes 0.5 points. Table~\ref{tab:services} lists the three stylised
services used in the other figures.

\begin{table}[h]
\centering
\small
\begin{tabular}{@{}lcccc@{}}
\toprule
Stylised service & gain $h$ & realised share $k$ & time cut $\tau$ & computing $d$ \\
\midrule
Eco-driving support & 10\% & 0.3 & 0 & 0.1\% \\
Reference service & 15\% & 0.5 & 5\% & 0.5\% \\
Time-saving service & 3\% & 0.5 & 10\% & 0.1\% \\
\bottomrule
\end{tabular}
\caption{Stylised services. The reference service stands for eco-routing or fleet management, the time-saving service for navigation and booking. Illustrative values, not measurements.}
\label{tab:services}
\end{table}

\section{Examining the doubts}\label{sec:tests}

The doubts are taken in the order of Section~\ref{sec:doubts}, with one addition: the
effect of low realisation, which matters for several of them.

\subsection{Scale and saturation (D1 and D2)}

D1 says we are looking at the wrong level: Jevons described growth across an
economy, and a framework for one service cannot show such growth. On that point D1
stands. What the framework can examine is a weaker claim that follows from D1 and D2
together: that a single service in a saturated market cannot cause enough extra travel
to backfire.

\begin{proposition}[Backfire threshold]\label{prop:mstar}
A measure causes energy backfire if and only if
\begin{equation}
m > m^* = \frac{a-d}{(1-a+d)\,(\beta_f a + \beta_t \tau)} .
\label{eq:mstar}
\end{equation}
\end{proposition}

For the reference service, $m^* \approx 2.6$: it backfires only if travel responds
more than two and a half times as strongly as the elasticities imply. Here the sceptic
is right, and saturation, which lowers the elasticities, moves the service further from
backfire.

\begin{figure}[t]
\centering
\includegraphics[width=0.75\textwidth]{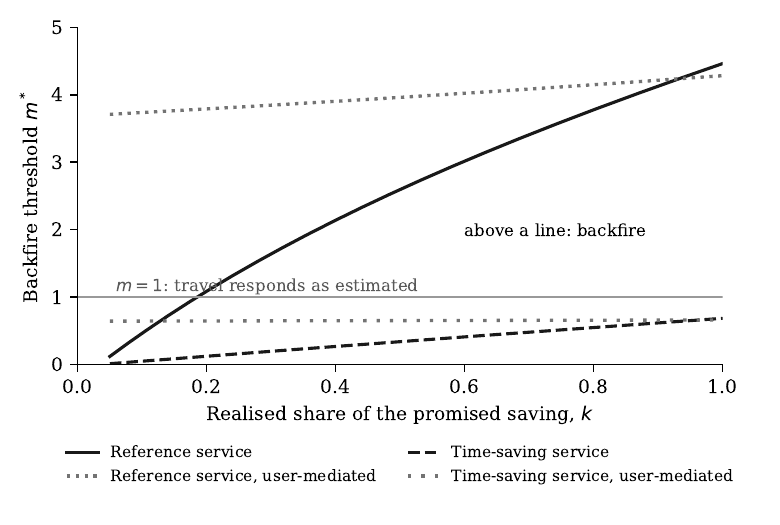}
\caption{Backfire threshold against the realised share $k$ for the reference service
and the time-saving service of Table~\ref{tab:services}, as network-wide measures (solid
and dashed) and as user-mediated services (dotted; computing per user twice the
network-wide value, so the two readings agree at $k = 0.5$). Above a line, energy use rises.}
\label{fig:backfire}
\end{figure}

A service that mainly saves time is different. Take one that offers 3\% in energy and
10\% in time, again half realised, with little computing. Its threshold is
$m^* \approx 0.34$: it backfires unless travel responds at a third of the estimated
strength or less (Figure~\ref{fig:backfire}). D2 narrows the case for backfire without
removing it. D1 stands as a difference of level, but it does not rule out backfire at
the level of a service.

For a user-mediated service the realised share almost drops out, because its saving and
its extra travel both scale with $k$. The threshold stays at about 4 for the
reference service and about 0.65 for the time-saving service, whatever $k$ is
(Figure~\ref{fig:backfire}, dotted lines).

\subsection{What is saved (D3): the doubt turns round}

D3 held that digital services save little fuel and should therefore cause little
rebound. Comparing the two channels shows the opposite, and why the classical argument missed
it.

\begin{proposition}[The fuel channel alone]\label{prop:fuel}
A measure whose only channel is cheaper kilometres ($\tau = 0$, $d = 0$) causes energy
backfire if and only if $m\,\beta_f\,(1-a) > 1$.
\end{proposition}

This is the classical condition in another form: through the price of energy alone,
backfire needs a response to fuel cost close to one, which is what the debate on the
Khazzoom and Brookes postulate turned on \citep{saunders1992,sorrell2009}. With
$\beta_f = 0.12$ it would need $m$ above about nine. An assessment that counts only
cheaper kilometres will therefore never find backfire with published elasticities.

\begin{figure}[t]
\centering
\includegraphics[width=0.75\textwidth]{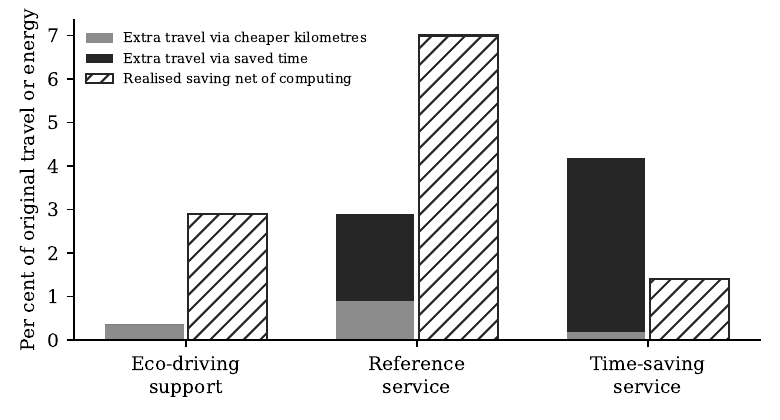}
\caption{Extra travel through cheaper kilometres and through saved time, against the realised
saving net of computing, for the stylised services of Table~\ref{tab:services}, $m = 1$.
Where the dark bar is taller than the hatched one, extra travel outweighs the saving.}
\label{fig:channels}
\end{figure}

The time channel has no such bound, because it does not depend on the energy saving: in
Eq.~\eqref{eq:nu} the term $\beta_t\tau$ can be large when $a$ is small. For the reference service, the time channel adds 2.0\% to
travel and the fuel channel 0.9\%, more than twice as much (Figure~\ref{fig:channels}).
For the service that mainly saves time, the time channel adds 4.0\% to travel against a
realised saving of 1.5\%, and the measure backfires.

The result, however, is conditional, and the condition is the weakest point of the argument. The
time elasticities were measured for travel time, but digital services save three kinds
of time: shorter journeys, less time spent searching, parking or booking, and time on
board that becomes useful in an automated vehicle. Only the first is what the
elasticities describe. Evidence that average travel time per person changes little while
distances grow \citep{metz2008} concerns long-run changes; it does not show that a few
minutes saved by a routing algorithm are spent in the same way. Whether the second and
third kinds induce as much travel has not, to our knowledge, been measured.

Let $\lambda$ be the share of the effective time cut that induces travel as clock time
does. The time-saving service then backfires at $m = 1$ as long as $\lambda$ exceeds
about 0.31, that is, as long as saved burden induces at least a third as much travel as
saved clock time. At $\lambda = 0.5$ it still raises energy use by 0.8\%. The
reference service cuts energy use for every $\lambda$.

So if a lower burden of travel induces demand even a third as strongly as saved travel
time does, the time channel outweighs the fuel channel for a service that mainly saves
time, and the doubt turns round. Digital services do not escape Jevons by saving little
fuel. They meet him by another road.

\subsection{Low realisation}

\begin{figure}[t]
\centering
\includegraphics[width=\textwidth]{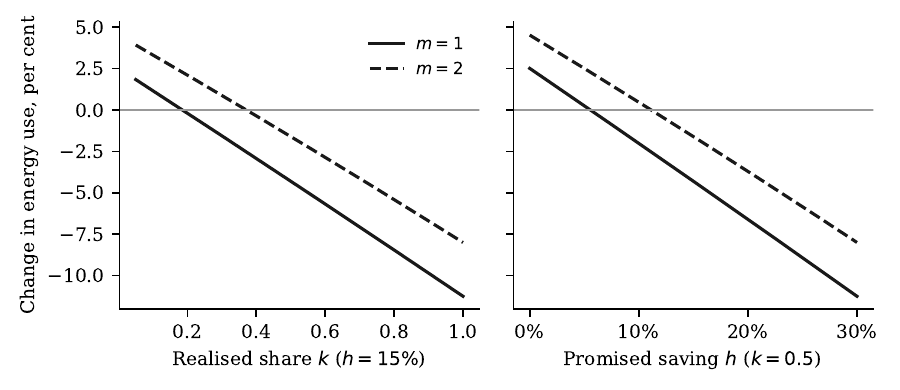}
\caption{Change in energy use against the realised share $k$ (left, $h = 15\%$) and the
promised saving $h$ (right, $k = 0.5$), for $m = 1$ and $m = 2$; $\tau = 5\%$,
$d = 0.5\%$. Illustrative values.}
\label{fig:nonlinear}
\end{figure}

In a network-wide measure the realised share $k$ matters more than one might expect. The
energy saving shrinks with $k$, but the time cut, which reaches all traffic, does not. Halving $k$ from 0.5 to 0.25 shrinks the cut from 4.3\% to
0.9\%; doubling it to 1 raises the cut to 11.2\% (Figure~\ref{fig:nonlinear}). At
$k = 0.5$ and $m = 1$ a promise below about 5.6\% backfires. A network-wide measure whose
promise is only partly kept is therefore more exposed to backfire, not merely less
useful; at $k = 0$ it raises energy use by 2.5\%. A user-mediated service behaves
differently, because its time cut shrinks with $k$ too, and at $k = 0$ nothing happens.
Claims about one class should not be carried over to the other.

\subsection{Digital services use energy (D4)}

A digital service needs computing, and its energy is counted directly against the saving.

\begin{proposition}[Digital overhead condition]\label{prop:overhead}
A measure avoids energy backfire if and only if its computing stays below
\begin{equation}
d^* = a - \frac{\nu}{1+\nu} .
\label{eq:overhead}
\end{equation}
\end{proposition}

For the reference service the condition allows computing of about 4.7\% of the
original energy use. Where the computing runs decides how fast a service uses up this
allowance. A computer on board a petrol or diesel vehicle draws its power from the engine
through the alternator, and only a small share $\eta$ of the fuel energy (after engine, belt and alternator) arrives as
electricity \citep{bradfield2008,thomas2011}. Counted in fuel, as $d$ is, each unit of
onboard electricity then costs $1/\eta$ units, and the same computer uses up the
allowance several times faster than in a data centre. How close real onboard systems
come to the limit is an empirical question. D4 is right that Jevons said nothing about
this loss, but it does not weaken his case; it adds a second route to the same end.

\subsection{Energy is not carbon (D5)}

Jevons counted coal; climate policy counts carbon dioxide. Let $\gamma$ be the carbon dioxide per kWh of grid
electricity relative to that of fuel.

\begin{proposition}[Energy and emissions]\label{prop:carbon}
With computing in data centres charged at the grid, emissions relative to before are
$(1+\nu)(1-a+\gamma d)$; with computing on board a fuel vehicle they are
$(1+\nu)(1-a+d)$, whatever the grid.
\end{proposition}

\begin{figure}[t]
\centering
\includegraphics[width=0.75\textwidth]{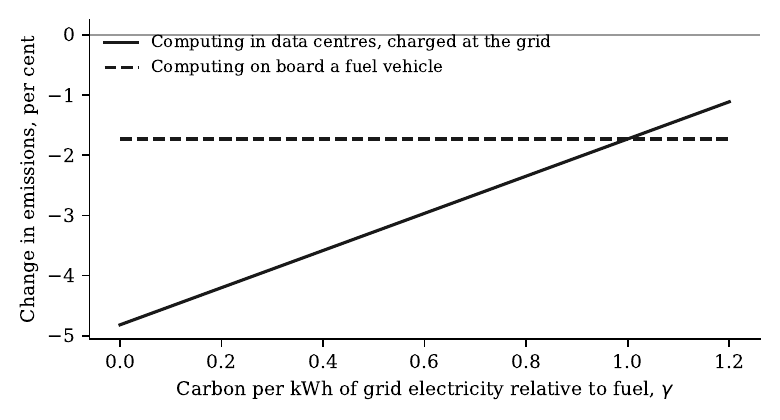}
\caption{Change in emissions against the carbon per kWh of grid electricity relative to
fuel, $\gamma$, for the reference service with computing of 3\% of the original
energy, in data centres or on board a fuel vehicle. Illustrative values.}
\label{fig:carbon}
\end{figure}

Only the electricity and fuel used while the service runs are counted, not the emissions from
building servers, sensors and vehicles. Within this boundary a clean grid,
$\gamma \to 0$, removes data-centre computing from the emissions account, but it does
nothing for a computer that runs on fuel (Figure~\ref{fig:carbon}). A measure can
therefore raise energy use and still cut emissions, and the reverse. D5 holds,
but only where the extra energy is electric and clean; for the fuel burnt on extra
kilometres and by onboard computers, energy backfire and emissions backfire coincide.
Electrifying the vehicles changes what a rebound costs in carbon, not whether it
happens.

Two cautions apply. Firstly, the emissions from building the hardware are not small for
automated driving: one life-cycle study puts the extra energy and emissions of its
sensors and computers at 3 to 20\% of those of the vehicle \citep{gawron2018}. Secondly,
$\gamma$ is an average. The extra electricity a new service needs may come from power
plants that emit more than the average \citep{seckinger2021}, which would raise
$\gamma$.

\subsection{Rules (D6)}

Three kinds of rule matter today, and they act on different terms of the framework:
performance standards, a price on carbon, and a binding cap on total emissions. ETS2
combines the last two. It caps the emissions of fuels for buildings and road transport
from 2028 \citep{ets2023,icap2026ets2}, and the allowance price passes into the price of
fuel. The cap is not rigid. If the allowance price rises above \texteuro{}45 per tonne
in 2020 prices, extra allowances are released from a reserve \citep[Article
30h(2)]{ets2023}. This keeps the price down, but it also means that the cap gives
way when demand is high.

EU standards limit the average carbon dioxide per kilometre of the new cars and vans
each manufacturer sells \citep{co2cars2023}. They say nothing about how far the vehicles
are driven, so they leave $\nu$ free, and an efficiency gain even helps a manufacturer
meet them. Their targets are under revision \citep{ec2025co2cars}, and further changes, to them
and to ETS2, cannot be ruled out. A weaker target would keep more fuel vehicles
on the road for longer, and with them the fuel channel and onboard computing that runs on
fuel. A carbon price raises the fuel cost per kilometre by a share
$c$, which lowers travel by $\beta_f c$. Extra travel becomes
$\nu = m(\beta_f a + \beta_t\tau) - \beta_f c$, and offsetting the time channel needs
\begin{equation}
c = \frac{m\,\beta_t\,\tau}{\beta_f} ,
\label{eq:price}
\end{equation}
which for the reference service is a rise in fuel cost of about a sixth. A carbon
price, including the allowance price of ETS2, thus pulls on the same lever as the fuel
channel, in the opposite direction: it makes every kilometre dearer instead of cheaper.
It can hold back extra travel from time savings, but only at a level well above today's,
and it acts on all driving alike.

Only a binding cap on the whole system removes emissions backfire. It does not remove
the behavioural rebound. Under a cap the measure no longer decides how much is emitted;
it decides how costly it is to stay within the cap. A service that induces extra driving
raises the demand for allowances and their price, and so shifts cost onto every other
user of fuel under the cap, including households that heat with gas or oil; where an
efficiency gain frees allowances, other emitters use them, so total emissions stay the
same (the waterbed effect; \citealp{perino2018}). Jevons's paradox then returns as a cost and a distributional problem
rather than as higher emissions. D6 holds conditionally: where a cap binds and covers the
whole system, emissions backfire is prevented, though rebound is not; where the cap is
softened by price stabilisation, or does not cover the energy concerned, it holds only
in part.

\section{Verdict: which doubts survive?}\label{sec:verdict}

The results are summarised in Table~\ref{tab:verdict}. The doubt about scale stands, and
with it the conclusion that Jevons's historical mechanism does not transfer. Saturation
narrows the case for backfire. The doubt about what is saved turns round, under a
condition we state. Computing adds a mechanism of its own, and the last two doubts
decide whether energy backfire becomes emissions backfire.

\begin{table}[h]
\centering
\small
\begin{tabular}{@{}>{\raggedright\arraybackslash}p{2.6cm}>{\raggedright\arraybackslash}p{3.4cm}>{\raggedright\arraybackslash}p{7.8cm}@{}}
\toprule
Doubt & Verdict & Why \\
\midrule
D1 Scale & Holds, but does not rule out backfire & Jevons's mechanism is economy-wide; a service-level framework cannot show it, yet energy backfire arises at the level of a service once $m > m^*$ (Result~\ref{prop:mstar}) \\
D2 Saturation & Holds in part & Lower elasticities raise the threshold ($m^* \approx 2.6$ here) but do not remove it; for a service that mainly saves time it is about 0.34 \\
D3 What is saved & Turns round, conditionally & The fuel channel alone needs $m\beta_f(1-a) > 1$; if the burden of travel induces demand like travel time, the time channel has no such bound and here adds twice as much travel (Result~\ref{prop:fuel}) \\
D4 Digital services use energy & Adds a mechanism & Computing must stay below $d^* = a - \nu/(1+\nu)$; on board a fuel vehicle each unit of electricity costs several units of fuel (Result~\ref{prop:overhead}) \\
D5 Energy is not carbon & Holds & Energy and emissions backfire diverge where the extra energy is clean electricity, counting only energy used while the service runs; for fuel they coincide (Result~\ref{prop:carbon}) \\
D6 Rules & Holds conditionally & A binding cap on the whole system prevents emissions backfire, though not rebound; standards leave travel free; a price offsets the time channel only at about a sixth on fuel cost \\
\bottomrule
\end{tabular}
\caption{The six doubts and what the framework shows about them. Illustrative values as in Section~\ref{sec:model}.}
\label{tab:verdict}
\end{table}

The sceptic is right on one point: backfire is not the rule. A service that
saves mostly fuel, whose promise is largely realised and whose computing is light, cuts
energy use even when travel responds more strongly than measured. Jevons's sentence,
read as a law, is wrong for such a service.

Read as a warning, it holds for a narrower group of services, and for a reason Jevons
did not give. Backfire becomes likely as four conditions come together:
\begin{enumerate}
\item the service saves mainly time, so that $\tau$ is large compared with the realised
cut $a$;
\item its promise is only partly realised, while the time cut of a network-wide measure
reaches all traffic;
\item its computing runs on fuel, where each unit of electricity costs several units of
fuel;
\item nothing holds travel back, whether a price, a limit on road space or a binding cap.
\end{enumerate}

These conditions differ from Jevons's in kind. His paradox ran through a whole economy
and the price of one fuel. The route found here runs through one service and the time
and burden of travel, and it needs no economy-wide effect. What it shares with his case
is the warning that a gain in efficiency can be spent on more of the activity it makes
cheaper. Adding economy-wide rebound or shifts from other modes would lower every
threshold we report, so on that account the verdict is cautious.

Three gaps in the evidence matter most. The first is the weakest link of the main
argument: we do not know whether time saved in searching, booking or on board induces
travel as strongly as time saved on the road, nor how observed savings translate into
$\tau$. The second is the realised share of real services; the one field study we know
of (of a single eco-routing app) suggests about half \citep{guo2022}, which is thin
ground for a general value. The third is $m$: no study yet tells how far a given road
price or access rule lowers it, and because $m$ and the elasticities act together, they
cannot be told apart in data. Here $m$ is only varied to see what happens; the large backfire
region of a time-saving service comes from its threshold lying below one, not from any
evidence about $m$. All three can be measured for real fleets.

\section{Conclusion}\label{sec:conclusion}

Jevons wrote that the economical use of fuel is not the same as a diminished
consumption. For digital services in road transport the sentence needs one change. The economical use
of \emph{time} is not the same as a diminished consumption either, and for digital
services it matters more. Services that make travel faster or easier invite more of it,
whatever they do for the energy of a single kilometre.

We began by doubting that a Victorian argument about coal could say anything about a
navigation app. Most of the doubts are well founded. Jevons's own mechanism does not
carry over to a single service, and backfire is far from inevitable. Yet the doubt that
seemed strongest, that digital services save little fuel and so cause little rebound,
points the wrong way. The rebound through the price of energy is small; the rebound
through saved time is likely to be larger, and the literature on Jevons's paradox, built on fuel
prices, has largely missed it.

For those who assess or buy digital transport services, three questions follow, each
answerable before a service is rolled out. How much of the promised
saving will actually arrive? How much time does the service save, compared with
energy? Where does its computing run? A service that fails on all three needs a
measure that holds travel back, or it may add to the emissions it was meant to cut.

Jevons is not a law of digitalisation. He is a warning about where an assessment draws
its boundary: around the kilometre, or around the travel the kilometre makes possible.

\appendix
\section{Notation}\label{app:notation}

\begin{table}[H]
\centering
\small
\begin{tabular}{@{}>{\raggedright\arraybackslash}p{1.6cm}>{\raggedright\arraybackslash}p{9.6cm}>{\raggedright\arraybackslash}p{2.6cm}@{}}
\toprule
Symbol & Meaning & Reference service \\
\midrule
$h$ & Promised saving: the share by which a measure would cut energy per vehicle-kilometre if everyone used it and followed its advice & 15\% \\
$k$ & Realised share: the part of the promised saving that actually arrives & 0.5 \\
$a$ & Realised cut in energy per vehicle-kilometre, $a = kh$ & 7.5\% \\
$\tau$ & Effective cut in the time and burden part of the cost of travel & 5\% \\
$\beta_f$ & Elasticity of travel with respect to fuel cost: per cent more travel when the fuel cost per kilometre falls by one per cent & 0.12 \\
$\beta_t$ & Elasticity of travel with respect to time cost & 0.40 \\
$m$ & Factor that scales the travel response: below one where prices or limits hold travel back, above one where freed road space attracts traffic & 1 \\
$\nu$ & Extra travel as a share of the original, $\nu = m(\beta_f a + \beta_t \tau)$ & 2.9\% \\
$d$ & Computing energy per vehicle-kilometre relative to the original propulsion energy per vehicle-kilometre, counted in fuel when on board a fuel vehicle & 0.5\% \\
$E_0$, $E_1$ & Energy use before and after the measure & \\
$m^*$ & Backfire threshold: the value of $m$ above which energy use rises (Result~\ref{prop:mstar}) & about 2.6 \\
$d^*$ & Largest computing load at which the measure still saves energy (Result~\ref{prop:overhead}) & about 4.7\% \\
$\eta$ & Share of fuel energy that reaches onboard electronics as electricity & \\
$\gamma$ & Carbon dioxide per kWh of grid electricity relative to that of fuel & \\
$\lambda$ & Share of the effective time cut that induces travel as clock time does & \\
$c$ & Rise in fuel cost per kilometre caused by a carbon price & \\
\midrule
D1 to D6 & The six doubts of Section~\ref{sec:doubts} & \\
ETS2 & Second Emissions Trading System of the European Union, covering fuels for buildings and road transport from 2028 & \\
\bottomrule
\end{tabular}
\caption{Symbols and abbreviations, with their values for the reference service.}
\label{tab:notation}
\end{table}

\bibliographystyle{plainnat}
\bibliography{references,jevons_extra}

\end{document}